\documentclass[preprint,12pt,authoryear]{elsarticle}

\usepackage{amsmath,amssymb}
\usepackage{graphicx}
\usepackage{booktabs}
\usepackage{tabularx}
\usepackage{hyperref}
\journal{Advances in Space Research}

\begin{document}
\begin{frontmatter}

\title{Neural network model for detecting auroral optical microbursts}

\author[inst1,inst2]{K.D. Shchelkanov}
\ead{shchelkanov.kd18@physics.msu.ru}
\author[inst1]{V.D. Nikolaeva}
\ead{nikolaeva.vera@gmail.com}
\author[inst1,inst2]{P.A. Klimov}
\ead{pavel.klimov@gmail.com}

\affiliation[inst1]{organization={Skobeltsyn Institute of Nuclear Physics, Lomonosov Moscow State University},city={Moscow},country={Russia}}
\affiliation[inst2]{organization={Lomonosov Moscow State University},city={Moscow},country={Russia}}

\begin{abstract}
We present the results of the development and testing of a neural network algorithm for the automated search and classification of optical microbursts (OMBs), a new class of transient auroral phenomena discovered in the PAIPS (Pulsating Aurora Imaging Photometer System) experiment on the Kola Peninsula. To search for and recognize OMBs in the project’s large data sets, a hybrid CNN-LSTM neural network architecture is proposed. The network is trained on experimental data from the imaging photometer operating at the Verkhnetulomskaya Observatory since 2021. Testing the model on two independent data sets, including data with a very low signal-to-noise ratio, demonstrated a high detection recall ranging from 93\% to 96\%. The developed algorithm effectively distinguishes OMBs from other anthropogenic and natural phenomena, including pulsating auroras. This makes it possible to automate the processing of archival and newly acquired data to form a complete OMB catalog.
\end{abstract}

\end{frontmatter}

\section{Introduction}
During the implementation of the PAIPS (Pulsating Aurora Imaging Photometer System) project, a new class of auroral phenomena was discovered — optical microbursts (OMB) \citep{klimov2024microbursts}. To date, PAIPS is a network of two spectrophotometers operating since 2021 on the Kola Peninsula, at the Verkhnetulomskaya and Lovozero observatories of the Polar Geophysical Institute. They continuously monitor the night sky in the ultraviolet (UV) range of 300–400 nm with a temporal resolution of $\sim$1 ms in single-photoelectron counting mode. This sensitivity makes the system a unique instrumental platform for studying weak but fast variations of auroral emission.

OMB are the optical response of the Earth’s atmosphere to impulsive precipitation of energetic electrons from the Earth’s outer radiation belt (ORB). Calculations of the characteristic energy of electrons causing OMB, based on spectroscopic analysis of optical emission, give an estimate of $\sim$100 keV, i.e., an energy in the range associated specifically with the ORB \citep{klimov2025optical}. At the same time, OMB are predominantly observed in the evening MLT (magnetic local time) sector, in the electron plasma sheet isotropization region, where the mechanisms leading to such structured electron precipitation are not so obvious. Preliminary analysis of low-orbit satellite data allows OMB to be linked to whistler waves generated in the ORB and at the electron isotropization boundary, which expands the understanding of the general dynamic couplings between the ORB, the plasma sheet, and the ionosphere \citep{artemyev2025microbursts}. This means that the isotropy boundary of the electron plasma sheet spans all temporal scales of precipitation: from microbursts to nearly stationary structures caused by scattering along magnetic field lines and persisting for several hours, i.e., on the order of the substorm cycle. Small-scale and fast perturbations at the inner boundary of the electron plasma sheet, on the one hand, complicate the interpretation of the magnetic field configuration in the equatorial region, but on the other hand, provide critically important information about the parameters of plasma injections and their relation to the particle acceleration source region.

In this regard, a key task is to understand the spatial distribution and dynamics of OMB occurrence at different L-shells. In the near future, the PAIPS network will be expanded by installing new photometers at lower latitudes, where interactions between the isotropization boundary and the ORB are expected under geomagnetic disturbance conditions. Expanding the observation network inevitably entails processing a larger volume of data. Currently, OMB are detected using a classical threshold trigger \citep{shchelkanov2024uv} and then verified by visual analysis. This approach may lead to the loss of a significant fraction of events due to their low intensity, as a result of which the contribution of microbursts to the dynamics of the quasi-trapped electron population in the ORB is underestimated.

In recent years, there has been a significant growth in the application of machine learning methods and neural networks (NNs) in various scientific disciplines. This approach demonstrates high efficiency in solving many problems in astrophysics, space physics, and geophysics, including studies of the magnetosphere, atmosphere, and ionosphere. The use of NNs becomes especially relevant in the analysis of long time series and the search for rare phenomena and anomalies.

For example, astronomical light curves are often sparse, irregular, and have variable measurement uncertainties, which makes standard time-series analysis methods ineffective for their classification. Photometric classification of supernovae faces difficulties due to the large volumes of astronomical data arriving in real time, which requires the use of advanced machine learning methods. The study \citep{demianenko2023supernova} evaluates the use of a multilayer perceptron, Bayesian NNs, and normalizing flows for approximating and classifying light curves. It is shown that on data from the Zwicky Transient Facility they outperform classical probabilistic models (Gaussian processes) both in accuracy and in speed. A new deep learning computational system automatically determines optimal time and frequency windows in astronomical light curves using an object detection model trained on data with incomplete labeling, ensuring accurate feature extraction at various time scales \citep{cui2024lightcurve}. Trained on data from the Kepler, TESS, and Zwicky Transient Facility astrophysical missions, the model achieves 87\% accuracy for classifying variable stars and transients, provides a reliable estimate of result uncertainty, and supports anomaly detection. Highly accurate NNs also effectively classify various light curves of variable stars, ensuring fast and accurate systematization of data \citep{mahabal2017deep}.

To recognize meteor signals against the background of intense atmospheric airglow in the ``UV-Atmosphere'' experiment, convolutional NNs were successfully applied \citep{zotov2023neural}. The use of the neural-network approach made it possible not only to radically accelerate analysis compared with the classical sliding-window algorithm but also to identify weak events with a low signal-to-noise ratio that were completely missed by traditional selection methods. It is worth noting that ``UV-Atmosphere'' is a matrix photometer based on multi-anode photomultiplier tubes, similar to the detectors used in the PAIPS project \citep{capel2018minieuso}.

High efficiency was demonstrated by the LUNCH architecture, developed for classifying high-energy transients from raw light curves \citep{zhang2025lunch}. These studies confirm that NNs are capable of reliably extracting a target signal without the need for preliminary background subtraction or the use of fixed-threshold triggers.

To identify hidden temporal patterns and short pulses, recurrent neural networks (RNNs), including long short-term memory (LSTM) architectures, are actively used.\ \citet{fernandes2025classification}\ successfully applied these methods to classify light curves of astrophysical transients. Modern approaches to detecting rare magnetospheric events rely on binary classification based on SYM-H indices and solar wind data using LSTM networks. For example, \citet{guastavino2024forecasting}\ showed that LSTM models with carefully selected loss functions (Score-Oriented Loss, SOL) can effectively detect rare events where SYM-H drops below –50 nT without using forecasts based on coronal mass ejection analysis. Similar recurrent architectures analyzed in \citep{telloni2023prediction} also demonstrate high sensitivity and specificity in detecting geoeffective disturbances. The ability of LSTM networks to retain the context of preceding observations makes them especially valuable for separating significant short-term bursts from random fluctuations.

A separate task in the application of NNs is the search for rare events and anomalies (which include the OMB considered in this work) in large time series. Standard neural-network algorithms under such conditions tend to ignore rare events. To ensure high sensitivity to rare signals, modifications at the algorithmic level are successfully applied. In particular, when processing photometric data from the GOTO telescope, high efficiency was achieved through a modification of the Focal Loss (FL) function \citep{burhanudin2021lightcurve}, which allows the model to be dynamically “penalized” for missing underrepresented examples.\ \citet{strahan2023predicting}\ demonstrate how NNs can solve partial differential equations for statistical estimation of the probability and characteristics of rare events, including natural atmospheric phenomena such as sudden stratospheric warmings. This approach makes it possible to work with short observed trajectories and detect rare events without resorting to long-term forecasting. Transfer learning methods for anomaly detection in spacecraft time series \citep{baireddy2021spacecraft} have shown that U-Net-like networks trained on synthetic data can effectively detect rare anomalies in multichannel time series. To detect rare plasma waves and magnetospheric transient structures, NNs are used that work with both spectrograms and magnetic field time series. The use of Self-Organizing Maps (SOM) \citep{vech2021novel} has shown that even without explicit labels it is possible to identify rare wave events that differ strongly from the rest of the data and concentrate in individual elements of the map’s output layer, i.e., a single neuron node on a two-dimensional grid. Such methods are well suited for searching for rare plasma waves in long time series from magnetospheric satellite missions. Experience with such methods proves that NNs can effectively learn from highly imbalanced datasets, specifically maximizing the recall of rare signals.

The aim of this study is to develop and test an NN for recognizing optical microbursts in PAIPS experiment data. Since OMB are very rare events and the main task is to compile a complete list of them, the main metric that the NN should optimize best is recall, while simultaneously keeping the number of false positives as low as possible. The resulting NN will substantially reduce the time required for analyzing PAIPS data and will subsequently be used to process archival data to search for OMB events missed during visual analysis, as well as to process newly acquired data from the expanding observation network.

\section{OMB in PAIPS photometer data}
The PAIPS project currently uses two high-sensitivity photometers for stereometric and spectrometric observations of auroral structure at millisecond resolution. One instrument is installed at the Verkhnetulomsky geophysical test site (VTL, 68.63° N, 31.78° E) and has been operating since September 2021 \citep{klimov2022system}. Since 2025, this photometer has been relocated to the subauroral Krasnoye Ozero station (SPB, 60.53° N, 29.72° E), where it performed measurements during the 2025/2026 season. The second detector was manufactured and installed at the Lovozero observatory (LOZ, 67.98° N, 35.01° E) in 2023. In the coming years, the Barentsburg observatory on Spitsbergen Island (BAB, 78.10° N, 14.24° E) will join the observation network. A map of the network, including future stations, is shown in Fig.\ 1.

This work is devoted to the development of a neural network based on data obtained from the VTL imaging photometer. Details of the instrumentation are described in \citep{klimov2022system}.

Optical microbursts are identified by analyzing the integrated emission intensity over the entire field of view of the photometer — the light curve. OMB are observed as long series of bursts, consisting of several successive pulses of optical emission. The characteristic duration of an individual series ranges from several tens of seconds to several minutes, and the duration of a group of events can be up to 2 hours. Each individual peak lasts up to 500 ms and has a complex temporal structure, including a sharp maximum that may be followed by a longer decaying afterglow \citep{klimov2024microbursts}. An example of an OMB is shown in Fig. 2 (a–c). In total, over the first three seasons of PAIPS operation, 94 OMB groups were recorded; detailed information on all events and their observation conditions is presented on the project website \url{https://uhecr.sinp.msu.ru/optical-microbursts.html}.

\begin{figure}[htbp]
\centering
\includegraphics[width=0.82\linewidth]{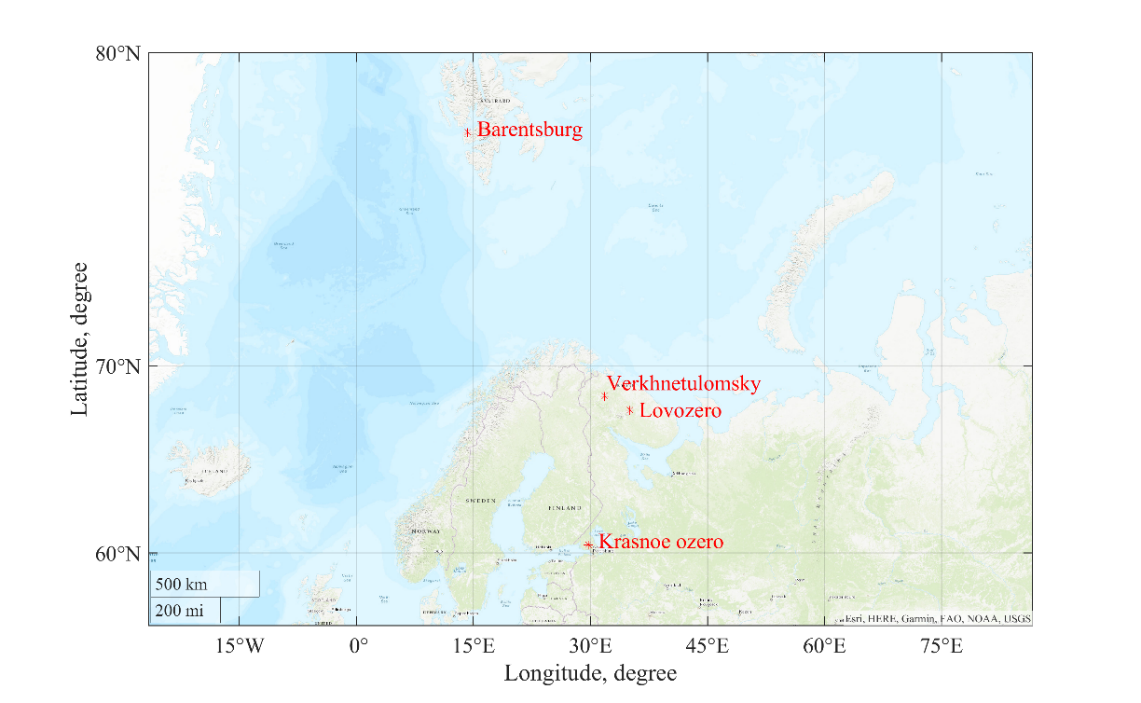}
\caption{Fig. 1. Location of the observation sites of the PAIPS project network}%
\label{fig:network}%
\end{figure}

\begin{figure}[htbp]
\centering
\includegraphics[width=\linewidth]{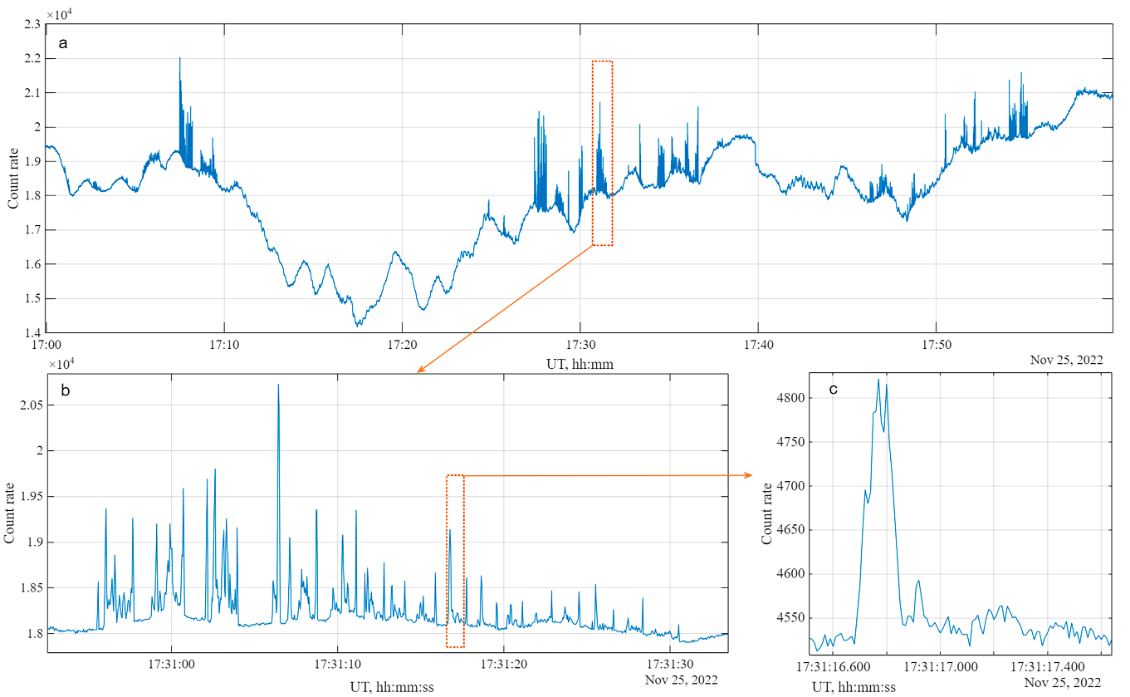}
\caption{Fig. 2. Example of a long group of OMB series (a); an individual OMB series (b); an example of a single burst with afterglow (c)}%
\label{fig:omb-examples}%
\end{figure}

For events recorded under favorable meteorological conditions (clear sky), an assessment of the spatial characteristics of microbursts was carried out \citep{klimov2025optical,shchelkanov2025spatial}. It was shown that three main spatial forms can be distinguished: localized spots, arcs, and diffuse glow across the entire field of view. Most events were recorded under cloudy conditions, which significantly complicates the use of the spatial characteristics of microbursts in developing the NN, since cloudiness partially or completely masks the spatial structure of the emission. As a result, the developed model relies exclusively on temporal profiles of integrated intensity, which ensures a uniform representation of data for all events and excludes the influence of unstable spatial features on event selection.

\begin{figure}[htbp]
\centering
\includegraphics[width=\linewidth]{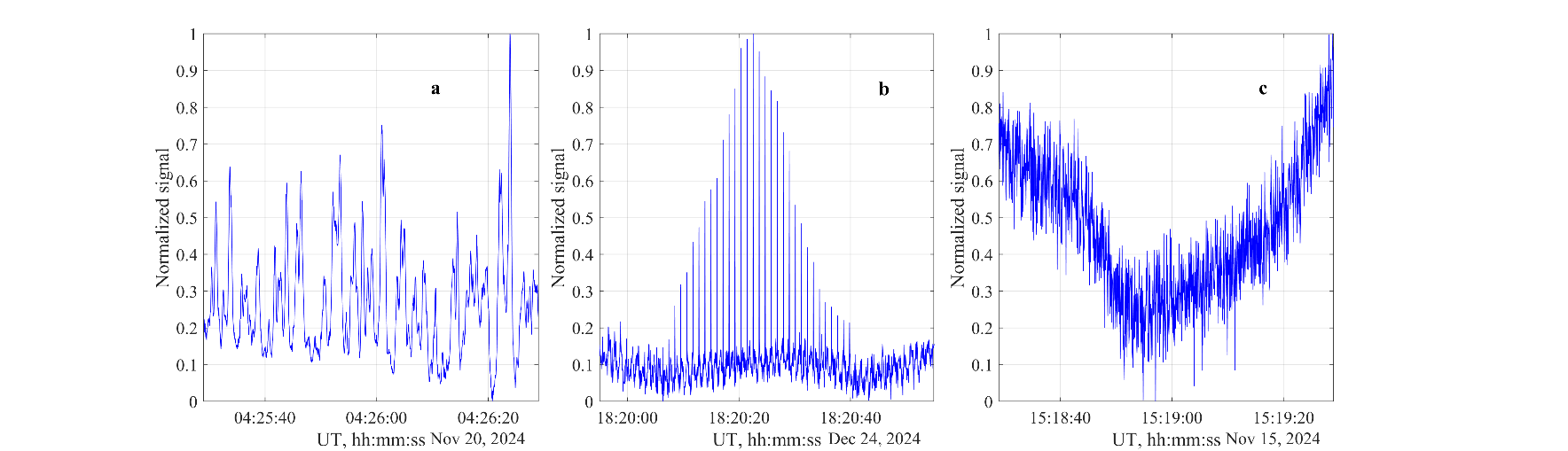}
\caption{Fig. 3. Light curves of non-OMB class events: PAs (a); airplane (b); high-amplitude noise (c)}%
\label{fig:non-omb}%
\end{figure}

In addition to OMB, other events with an impulsive temporal structure are also found in the photometer light curves. When developing the NN, it is necessary to take into account the presence of such cases in order to form a class of non-OMB events. These phenomena include the following.

\begin{enumerate}
\item Pulsating auroras (PsA). They are often observed in the auroral zone and are directly related to substorm processes occurring against a background of high geomagnetic activity. PsA are characterized by a step-like temporal structure with distinct “on” and “off” phases, sometimes with internal modulation within each phase (Fig. 3, a).
\item An airplane passing near the detector’s field of view (see Fig. 3, b) creates a periodic signal that is significantly brighter than OMB, has strict periodicity, and has a characteristic light-curve shape.
\item Finally, the data may contain a signal with a high noise level caused by electromagnetic interference (see Fig. 3, c).
\end{enumerate}
\section{Data preparation for neural-network development and its architecture}
In the first measurement season of 2021/2022, the VTL detector carried out measurements with a temporal resolution of 40 ms. Starting from the 2022/2023 season, after a software modification, the resolution was increased to 1 ms. To build the NN, it is necessary to use data with a uniform temporal resolution. The training set for the NN was formed from data with a temporal resolution of 40 ms, since OMB events were discovered in the first observation season and they are well identified when the temporal resolution is reduced to this value in subsequent seasons (the characteristic duration of microbursts is on the order of hundreds of milliseconds).

To preserve the recognizability of microbursts during NN training, all OMB data included in the training set were divided into samples of 1500 points (1 min with a temporal resolution of 40 ms). The set for non-OMB events was formed using the same window. During data preprocessing, the background level was subtracted, and the signal intensity in each sample was normalized to the maximum value. The training set contains $\sim$3800 events distributed over two classes: OMB and non-OMB\@. The OMB class contains $\sim$600 one-minute segments, and the non-OMB class contains $\sim$3200.

For classification, a hybrid CNN-LSTM NN architecture was chosen. The architecture was designed taking into account the specifics of the data and includes several specialized computational blocks.

The first block consists of three one-dimensional convolutional layers (Conv1D) with 32, 64, and 128 filters and a kernel size of 5. These layers extract local temporal patterns. Each convolutional layer is accompanied by batch normalization, a ReLU activation function, a MaxPooling1D subsampling operation with a factor of 2, and a Dropout layer with a dropout rate of 0.2. After the third convolutional block, feature maps of of size (187, 128) are formed, which are fed into the recurrent block.

The second recurrent block receives the extracted feature maps to analyze long-term temporal dependencies. The recurrent block includes two bidirectional LSTM layers: the first contains 128 units and returns a sequence of hidden states, while the second contains 64 units and forms the final feature vector. Dropout layers with a probability of 0.3 are used between the LSTM layers and after the second LSTM\@. The bidirectional architecture (Bidirectional LSTM) ensures simultaneous consideration of both the preceding and subsequent context of the signal, which is important for accurate identification of complex patterns against a background of noise. This block is intended primarily to filter out events similar to OMB based on characteristic temporal features, in particular, the airplane signal consisting of strictly periodic bursts (see Fig.\ 3, b).

\begin{figure}[htbp]
\centering
\includegraphics[width=\linewidth]{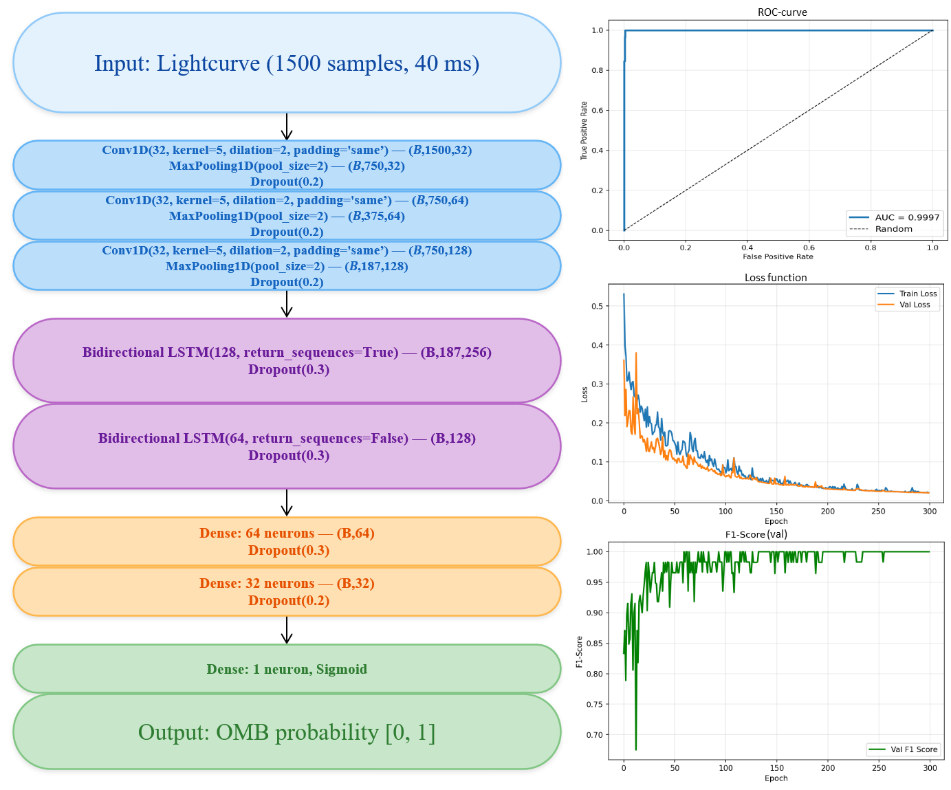}
\caption{Fig. 4. Neural network architecture for OMB classification (a); details are given in the text. Training quality metrics (b): ROC curve (AUC = 0.99), dynamics of the training and validation loss functions, and F1 score on the validation set}%
\label{fig:architecture}%
\end{figure}

The third block — two fully connected layers with dimensions of 64 and 32 neurons with ReLU activation and Dropout layers with probabilities of 0.3 and 0.2, respectively — aggregates the features, and the final binary classification is performed by an output neuron with a sigmoid function, which calculates the final probability of the target event being present in the range from 0 to 1.

To prevent overfitting, L2 regularization with a coefficient $\lambda = 10^{-4}$ is applied to all weights. Additional training stability is provided by early stopping and adaptive learning rate reduction algorithms. The model is trained using binary cross-entropy and taking into account class imbalance through weighting coefficients of the loss function. Let $p_i$ be the OMB class probability returned by the output neuron for the $i$th one-minute segment, and $y_i \in \{0,1\}$ be the corresponding label. The class weights $w_1$ (for OMB) and $w_0$ (for non-OMB) are calculated according to the balanced class weights rule based on the empirical proportions of the classes in the training set. Then the loss function has the form:\begin{equation}
\mathcal{L}=-\frac{1}{N}\sum_{i=1}^{N}\left[w_1y_i\log(p_i)+w_0(1-y_i)\log(1-p_i)\right].
\label{eq:weighted-bce}
\end{equation}

This allows the model to pay more attention to rare OMB events while maintaining robustness to noise and numerous negative examples.

The NN architecture is shown in Fig. 4, a. Additional parameters and feature tensors are given for each layer. The batch size B is 16. Fig. 4, b also presents the NN training quality metrics. The model quality was assessed based on analysis of the loss function dynamics, the ROC curve, and the F1 score; the use of the accuracy metric was excluded due to the imbalance of the training set, under which this indicator quickly exceeds 0.97 and and becomes uninformative. The plots of the training and validation loss functions demonstrate stable convergence and a smooth synchronous decrease without signs of overfitting throughout all 300 epochs, which confirms the correctness of the chosen training strategy.

The high generalization ability of the algorithm is confirmed by the ROC curve with an area under the curve of 0.99 (AUC), indicating an almost ideal ranking of classes across the entire range of thresholds. Additionally, the dynamics of the validation F1 illustrate the behavior of the model directly at the operating point: the metric quickly reaches its maximum and stabilizes near 1.0, guaranteeing an optimal balance between precision and recall when applied to real data. Taken together, these metrics indicate successful training of the NN, its robustness to data imbalance, and high reliability of predictions. However, during actual use of the NN for event selection, the classification threshold is initially chosen below the value that would yield the maximum metric values on the validation set. This approach minimizes missed microbursts and include all potential candidates in the preliminary list.

\begin{table}[htbp]
\centering
\caption{Size and composition of the two datasets; metrics and results of neural network testing for each of them}%
\label{tab:test-results}%
\small
\begin{tabularx}{\linewidth}{@{}>{\raggedright\arraybackslash}p{0.22\linewidth}>{\raggedright\arraybackslash}X>{\raggedright\arraybackslash}X@{}}
\toprule
Parameter & Test Set 1 & Test Set 2 \\
\midrule
Time interval & 14–23 November 2024 & 4 and 16 November 2024, 12 and 15 February 2025 \\
Total number of 1-minute segments & 13,578 & 3,914 \\
Presence of OMB and non-OMB & Full set of events, including OMB and PsA & Only 5 OMB groups plus background noise \\
Background complexity & Diverse background: meteors, airplanes, satellites, noise & Complex noisy background with sharp fluctuations \\
True Positives (TP) & 24 & 26 \\
True Negatives (TN) & 13,531 & 3,882 \\
False Positives (FP) & 22 & 4 \\
False Negatives (FN) & 1 (partial miss) & 2 (the same weak OMB across two adjacent frames) \\
Precision & 52\% & 87\% \\
Recall & 96\% & 93\% \\
TP/FP & 24/22 & 26/4 \\
\bottomrule
\end{tabularx}
\end{table}

\section{Testing of the neural network on PAIPS photometer data}
The NN was tested on two preprocessed datasets with the following characteristics: the first dataset is typical of photometer operation under conditions of elevated geomagnetic activity with a large number of fast emission forms, and the second was specially selected to evaluate the model’s performance on heavily noisy datasets. A comparison of the dataset characteristics is given in the table. Based on the NN classification results, expert validation of the model’s performance was carried out (visual analysis of light curves together with all-sky camera images), and the main evaluation metrics were calculated.

\subsection{Neural network testing: Test data set 1}
As an independent test set that did not participate in the NN training process, data from the fourth measurement season from November 14 to 23, 2024, were used. The selected dataset is representative due to the presence of both OMB events \url{https://uhecr.sinp.msu.ru/omb-season4.html} and all types of non-OMB events. This time period coincided with a weak geomagnetic storm with a Dst index decrease to –43 nT and high substorm activity in the auroral zone according to the dynamics of geomagnetic AE indices. Such a geomagnetic environment ensured observation of all auroral forms, including PsA. The selected dataset also contains meteors, airplane and satellite signals, as well as heavily noisy data sections. The total volume of data in this test was 13,578 one-minute segments.

The classification results for the first test dataset are presented in the table. During the analysis, the NN assigned 46 segments of the set to the OMB class, 24 of which were true positives and 22 were false positives. The model’s precision was 52 percent. Despite the low precision, the recall metric reached 96\%, which is critically important for this study: since microbursts are extremely rare events, the algorithm’s priority is to minimize missed detections. In addition, while processing the first dataset, the neural network found one new OMB event that had been missed earlier during visual analysis (Fig.\ 5, a). The OMB bursts themselves are marked with red dots. An example of a false-positive detection is shown in (Fig.\ 5, b). A fragment with PsA was mistaken for an OMB\@.

One false-negative detection was recorded. However, this one-minute segment was part of a longer OMB event, the remaining fragments of which were classified correctly, so this did not lead to its actual omission.

\subsection{Neural network testing: Test data set 2}
The next stage of testing was verification of the algorithm on the second dataset, whose distinctive feature is the presence of events with a low signal-to-noise ratio. The purpose of this test was to assess the NN’s sensitivity to faint patterns and to check its robustness against missing such phenomena. Initially, during visual selection, five OMB groups were identified in this test dataset; they were also detected in the fourth observation season, which was not included in the training set.

The analysis involved 3,914 one-minute segments created from measurement data of November 4 and 16, 2024, as well as February 12 and 15, 2025. The testing results are also presented in the table. During data processing, the algorithm recorded 30 positive detections, of which 26 were classified as true positives and 4 as false positives. The model’s precision reached 87\%, which demonstrates high recognition reliability on this set. The final recall value was 93\%.

\begin{figure}[htbp]
\centering
\begin{minipage}[t]{0.48\linewidth}
\centering
\includegraphics[width=\linewidth]{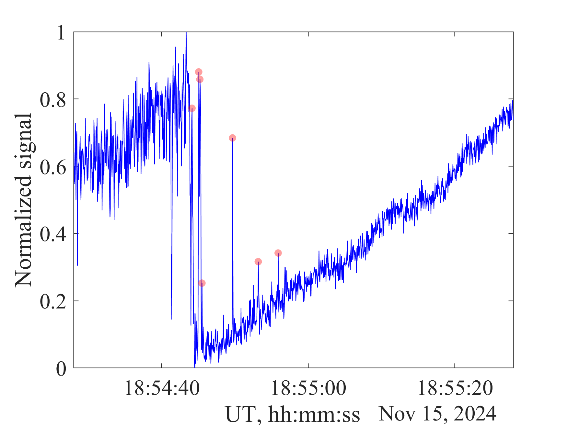}\\[-1mm]
\small (a)
\end{minipage}\hfill
\begin{minipage}[t]{0.48\linewidth}
\centering
\includegraphics[width=\linewidth]{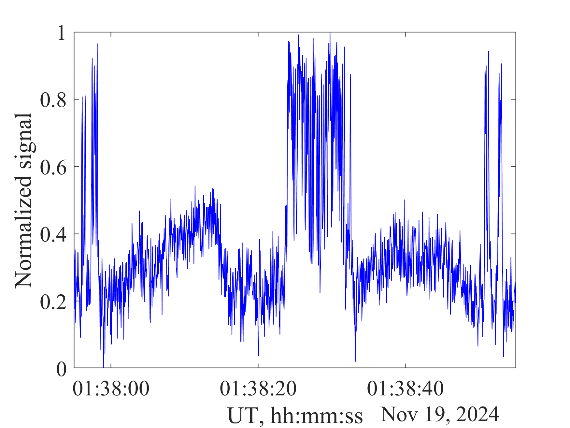}\\[-1mm]
\small (b)
\end{minipage}
\caption{Fig. 5. OMB detected by the neural network that were missed during visual analysis (a); a fragment of PsA mistaken by the neural network for OMB (b)}%
\label{fig:test1-examples}%
\end{figure}

\begin{figure}[htbp]
\centering
\begin{minipage}[t]{0.48\linewidth}
\centering
\includegraphics[width=\linewidth]{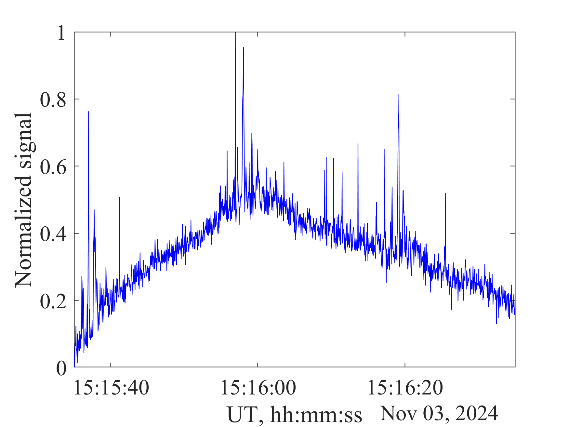}\\[-1mm]
\small (a)
\end{minipage}\hfill
\begin{minipage}[t]{0.48\linewidth}
\centering
\includegraphics[width=\linewidth]{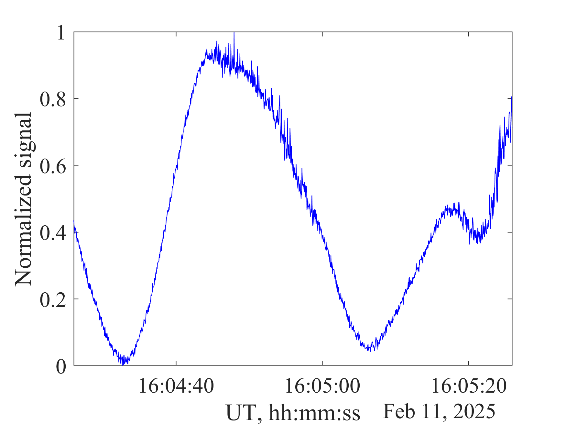}\\[-1mm]
\small (b)
\end{minipage}
\caption{Fig. 6. Example of OMB detected by the NN (a); a weak signal-to-noise event missed by the NN against a complex background (b)}%
\label{fig:test2-examples}%
\end{figure}

Despite the high metric values, the algorithm missed one event with an extremely low amplitude. Analysis of this false-negative detection showed that extremely weak pulses may not be recognized by the model when they are superimposed on a complex background signal with sharp fluctuations. Examples of events detected and missed by the NN are shown in Fig. 6.

\subsection{Comparison of neural-network testing performance between the two test data sets}
The first test dataset showed that the NN performs well under realistic, geophysically complex conditions with high recall, capturing even rare and subtle OMB\@. At the same time, the key problem in the first dataset is the high level of FP, which is explained by the presence of a wide range of auroral and anthropogenic events (PsA, airplanes, satellites, meteors) that the model sometimes interprets as OMB\@. Furthermore, it detected a new OMB event that had been missed during visual analysis, which highlights its potential for searching for rare and weak microbursts.

The second dataset is substantially smaller in volume but is purposefully enriched with problematic cases having a low signal-to-noise ratio. Testing of the model on the second test dataset confirmed that the model maintains high sensitivity and significantly improves precision when processing weak OMB against a background of noise. The number of false positives decreased by almost a factor of five, which indicates “cleaner” and more stable OMB recognition at weak signals, although at extremely low amplitudes and against a complex background, individual events may still be missed.

Recall remains high in both cases (>90\%), which justifies the use of this NN for OMB search, for which the priority is to minimize missed events, even under noise conditions.

\section{Conclusion}
A neural network has been developed that successfully solves the problem of classifying optical microbursts in PAIPS photometer data. A binary classifier has been implemented on a hybrid architecture consisting of convolutional (CNN) and LSTM blocks.

The most important characteristic of an NN when searching for rare phenomena, which include OMB, is recall — a quality metric in classification tasks that measures the proportion of correctly identified true positive examples out of the total number of all real positive cases. The neural network was tested on two preprocessed datasets that differ in their characteristics and are intended for a comprehensive assessment of the model’s performance under various conditions. The first dataset is representative of the typical operating mode of the PAIPS photometer under elevated geomagnetic activity: it contains a significant number of fast emission forms, including pulsating auroras. The second dataset was purposefully formed from noisy observation fragments in order to verify the model’s robustness to strong artifacts, such as instrumental noise and background signal fluctuations, and to provide a reliable assessment of its applicability under extreme conditions.

The model demonstrated a high recall value: 96\% on the first dataset and 93\% on the second. The NN detected series of optical microbursts that had not previously been identified during visual analysis by an expert. The substantial share of false-positive detections of the model (the model’s precision was 52\% and 87\% for the two test datasets, respectively) is not critical for this type of classification, and the model can be successfully applied to the entire dataset. However, further improvement of the model (modification of preprocessing and postprocessing algorithms, training parameters, or the composition of the training set) can also address the task of reducing the number of false-positive events.

Thanks to the automation of the search, the processing of large volumes of data is significantly accelerated, which is especially important in light of plans to expand the observation network. In the near future, the algorithm is planned to be applied to archival data from the first three PAIPS seasons (2021–2024, Verkhnetulomskaya; 2025–2026, Krasnoye Ozero) and to all data from the second photometer at Lovozero (2023–2026).

\section*{Acknowledgements}

The study was carried out within the framework of the state assignment of Lomonosov Moscow State University. K.D. Shchelkanov expresses gratitude to the Basis Foundation for the Development of Theoretical Physics. The authors also thank M.Yu. Zotov for valuable advice and discussions.

\bibliographystyle{elsarticle-harv}
\bibliography{references}

\end{document}